\documentclass[11pt]{article}
\usepackage{graphicx} % Required for inserting images
\usepackage{amssymb}
\usepackage{bm}
\usepackage{rpmacros}
\usepackage{fullpage}
\usepackage{comment}
\usepackage{xcolor}
\usepackage{enumitem}
\usepackage[noend]{algpseudocode}
\usepackage{algorithm}
\usepackage{algorithmicx}
\usepackage{float}
\usepackage[left]{lineno}

\newcommand{\C}{\mathbb{C}}
\newcommand{\rev}{\operatorname{rev}}
\newcommand{\supp}{\operatorname{supp}}
\newcommand{\spar}{\operatorname{spar}}

\newcommand{\lc}{\operatorname{lc}}
\newcommand{\norm}[1]{\lVert #1 \rVert}
\newcommand{\Otilde}{\widetilde{O}}

\usepackage[colorlinks=true, linkcolor=blue, citecolor=blue, urlcolor=blue, pagebackref]{hyperref}

\hypersetup{
  linkcolor=[rgb]{0,0.4,0.6},
  citecolor=[rgb]{0, 0.4, 0.6},
  urlcolor=[rgb]{0.6, 0.2, 0.2}
}

\usepackage{nth}
\usepackage{intcalc}
\usepackage{etoolbox}
\usepackage{xstring}
\hypersetup{
}

\usepackage{ifpdf}
\ifpdf
\else
\usepackage[quadpoints=false]{hypdvips}
\fi

\newcommand{\ECCCurl}[2]{http://eccc.weizmann.ac.il/report/\ifnumcomp{#1}{>}{93}{19}{20}#1/#2/}

\newcommand{\shortECCC}[2]{\texttt{\href{http://eccc.weizmann.ac.il/report/\ifnumcomp{#1}{>}{93}{19}{20}#1/#2/}{eccc:TR#1-#2}}}

\newcommand{\parseECCC}[1]{% Takes a string of the form TRxx/xxx or
\StrSubstitute{#1}{TR}{}[\tmpstring]%
\IfSubStr{\tmpstring}{/}{ %assuming string is of the form TRxx/xxx
\StrBefore{\tmpstring}{/}[\ecccyear]%
\StrBehind{\tmpstring}{/}[\ecccreport]%
}{% assuming string is of the form TRxx-xxx
\StrBefore{\tmpstring}{-}[\ecccyear]%
\StrBehind{\tmpstring}{-}[\ecccreport]%
}%
\shortECCC{\ecccyear}{\ecccreport}}

\title{Random Access to Dense Quotients in Lacunary Exact Division}
\author{
   Chandra Kanta Mohapatra\thanks{chandra.mohapatra@aalto.fi. The author is supported by Helsinki Institute for Information Technology (HIIT) postdoctoral fellowship. A part of this work was done when the author was a postdoctoral fellow at Chennai Mathematical Institute, India.} \\[0.15em]
    Department of Computer Science, Aalto University}

\date{}

\usepackage{amsthm}
\usepackage{thmtools,thm-restate}

\numberwithin{equation}{section}
\declaretheoremstyle[bodyfont=\it,qed=\qedsymbol]{noproofstyle}

\declaretheorem[name=Observation,numbered=no]{observation*}

\declaretheorem[numberlike=equation]{theorem}

\declaretheorem[name=Theorem,numbered=no]{theorem*}

\declaretheorem[numberlike=equation]{lemma}
\declaretheorem[name=Lemma,numbered=no]{lemma*}

\declaretheorem[name=Corollary,numbered=no]{corollary*}

\declaretheorem[numberlike=equation]{proposition}
\declaretheorem[name=Proposition,numbered=no]{proposition*}

\declaretheorem[name=Claim,numbered=no]{claim*}

\declaretheorem[name=Conjecture,numbered=no]{conjecture*}

\declaretheorem[name=Question,numbered=no]{question*}

\declaretheoremstyle[bodyfont=\it,qed=$\lozenge$]{defstyle} 

\declaretheorem[numberlike=equation,style=defstyle]{definition}
\declaretheorem[unnumbered,name=Definition,style=defstyle]{definition*}

\declaretheorem[numberlike=equation,style=defstyle]{example}
\declaretheorem[unnumbered,name=Example,style=defstyle]{example*}

\declaretheorem[unnumbered,name=Notation=defstyle]{notation*}

\declaretheorem[unnumbered,name=Construction,style=defstyle]{construction*}

\declaretheorem[numberlike=equation,style=defstyle]{remark}
\declaretheorem[unnumbered,name=Remark,style=defstyle]{remark*}

\begin{document}
\maketitle
\begin{abstract}

Let $\F$ be a field. We ask when a $t$-sparse univariate polynomial $h \in \F[x]$ can have a factor $g$ of degree $D$ that is arbitrarily dense, with its sparsity independent of $t$, even though the cofactor $f$ in $h = fg$ has low degree $d \ll D$ and is therefore sparse. When this happens, what structure does this enforce on its factors $f$ and $g$? We use the classical correspondence between rational generating functions and linear recurrences to observe that, on each stretch between consecutive exponents of $h$, the coefficients of $g$ follow a linear recurrence whose characteristic polynomial is the reversal of $f$. This helps to construct an infinite family of sparse univariate polynomials with arbitrarily dense factors, which extends to multivariates via tensoring.

We then use the above set up to study exact division in the \emph{lacunary} (or \emph{supersparse}) setting, where exponents are written in binary. Given integer polynomials $h$ in lacunary representation with at most $t$ terms and $f$ of degree at most $d$ in its coefficient representation, with the promise that $f\mid h$, the quotient $g=h/f$ may have exponentially many terms, so $g$ cannot be written down efficiently in general. We give a deterministic algorithm that computes any arbitrary  coefficient of the quotient $g$ in time polynomial in the lacunary input size, and is independent on the number of terms in $g$. This enables \emph{random} (direct) access to obtain arbitrary coefficients of $g$ without long division; and can be extended to compute a batch of coefficients, in parallel. In the preprocessing step, our algorithm builds a data structure that stores $td$ many coefficients of $g$. Thereafter, any $M$ quotient coefficient queries can be answered faster using this data structure compared to answering them individually. 

A key ingredient is that the coefficients of $g$ form a piecewise linear recurrence with at most $t$ pieces, along with an efficient height bound on the coefficients themselves. In our setting of low-degree divisors, we give a better height bound for the quotient coefficients $$\norm{g}_{\infty}\le t\,\norm{h}_{\infty}(\deg h)^{d-1},$$ whose exponent $d-1$ is tight; it improves a recent height bound of Nahshon and Shpilka.

\end{abstract} 

\section{Introduction}\label{sec:intro}

A degree-$d$ univariate polynomial can be stored either in its \emph{dense} representation by listing all $d+1$ coefficients, or in the \emph{sparse} representation where only the nonzero coefficients together with their exponents are stored. The number of terms with nonzero coefficients is its \emph{sparsity}. The gap between the degree and sparsity makes computation with sparse polynomials both useful and delicate.

This gap is at its extreme in the \emph{lacunary} (or \emph{supersparse})
encoding, which we use throughout. In the lacunary setting, a polynomial $h=\sum_{j=1}^{t}h_{m_j}x^{m_{j}}\in\Z[x]$ is stored in the form of list of pairs $(h_{m_j},m_{j})$ with the coefficients $h_{m_j}$ and exponents $m_{j}$ written in \emph{binary}. Thus the input size can be at most $t\,(\tau+\ell)$ bits, where $\tau$ bounds the bit-size of the coefficients $h_{m_j}$ and $\ell:=\bigl\lceil\log_{2}(1+\deg h)\bigr\rceil$ is the bit-size of the degree. A key point about this encoding is that any procedure whose running time is proportional to $\deg h$ is exponential-time, and hence inefficient. In this work, we first study the structure of cofactors, which will be subsequently used in the later part for the lacunary exact division problem.

Multiplying two polynomials usually increases the number of terms, but at times it can significantly reduce the number of terms. For example, 
\begin{equation}\label{eq:gp}
(1-x)\,\bigl(1+x+x^{2}+\cdots+x^{D}\bigr)\;=\;1-x^{D+1},
\end{equation}
where the second factor has $D+1$ terms but the product has only two, for
every value of $D$. A related classical question, posed by R\'edei and studied by R\'enyi~\cite{Ren47} and Erd\H{o}s~\cite{Erd49}, is how small the number of terms in the square of a polynomial can be.

Our first question is when, and why, such a collapse occurs, and what it forces the dense factor to look like. In our setup, we assume $f$ to be a low-degree polynomial, hence sparse; $g$ is a dense polynomial (or a formal power series) whose degree can be arbitrarily large compared to the degree of $f$, and $h$ is their sparse product of high degree. We now state the structural result.

\begin{theorem}[Informal; see \autoref{thm:forward},
\autoref{thm:powerseries} and~\autoref{thm:poly}]\label{thm:informal1}
Let $\F$ be any field and $f \in \F[x]$ be a degree $d$ polynomial with $f(0) \neq 0$, and $g\in\F[x]$ or $g\in\F[[x]]$. Then the product $h=fg$ is sparse if and only if the coefficients of $g$ satisfy a linear recurrence with characteristic polynomial $\rev(f)$ everywhere except at the exponents where $h$ has nonzero coefficients. Alternatively, if $h$ has $t$ nonzero terms, it implies,
\begin{enumerate}[label=\textup{(\roman*)}]

\item when $g$ is a power series, it is a linear combination of exactly $t$ shifted copies of the fundamental recurrence sequence generated by $1/f$;

\item when $g$ is a polynomial, its coefficients satisfy the same recurrence on each stretch between consecutive exponents of $h$, changing only at those
exponents.
\end{enumerate}
\end{theorem}

Note that \eqref{eq:gp} is a special case of the above theorem. See \autoref{thm:forward} and the discussion thereafter.

\begin{remark}\label{rem:scale-f}
We assume $f(0)\neq0$ throughout, without loss of generality. Writing $f=x^{a}\tilde f$ with $\tilde f(0)\neq0$, the divisibility promise gives $x^{a}\mid h$.  Dividing by $f$ is dividing by $\tilde f$ after shifting the exponents of $h$ down by $a$, which leaves $g$ unchanged and takes linear time in the lacunary encoding. All statements involving $\rev(f)$ are then read with $\tilde f$ in place of $f$, so that the associated linear recurrence has order $\deg\tilde f=d-a$.
\end{remark}

\subsection{A Computational Question}\label{sec:compquestion}

As seen above, the structural result describes the dense cofactor $g$ over arbitrary fields. Next we turn to the algorithmic question, where the aim is to explicitly compute a target set of coefficients of $g$ efficiently, assuming we know the other low-degree cofactor $f$. The problem can be rephrased in form of lacunary exact division problem as stated below.

\paragraph*{Problem Setup.}\label{par:prob-stmt}
Let $h=\sum_{j=1}^{t}h_{m_{j}}x^{m_{j}}\in\Z[x]$ be a $t$-sparse polynomial given in lacunary representation with $\deg h<2^{\ell}$, and let $f=\sum_{i=0}^{d}f_{i}x^{i}\in\Z[x]$ be a degree $d$ primitive polynomial given in the dense representation with $f_{0}\neq0$, where $\tau$ bounds the bit size of the coefficients of both $f$ and $h$. Assume the promise $f\mid h$, and let $g=h/f\in\Z[x]$. Given arbitrary query indices $N_{1},\dots,N_{M} \in [0,\,\deg(h)-d] $, compute the coefficients $g_{N_{1}},\dots,g_{N_{M}}$ efficiently, where $g_{N}$ denotes the coefficient of $x^{N}$ in $g$. The total input size for the problem is at most $t(\tau+\ell)+(d+1) \tau+M \ell$ bits.
%\medskip

The \emph{search} version, that is exact-division, remains output-sensitive in general whenever the quotient is dense, and the running time is allowed to scale with the quotient sparsity~\cite{davenport2009sparsity}. The \emph{decision} version, asks whether $f$ divides $h$, that is, whether the remainder is zero without caring the quotient. However, these formulations do not help us. We do care about the quotient and not merely its existence, yet we cannot afford to write all of it down as given in~\eqref{eq:gp}, since it has exponentially many terms in the lacunary input size. This leads us to ask for individual coefficients of $g$ instead: given a position, or a list of $M$ positions, compute the corresponding coefficient(s) directly, without producing the rest of the quotient. 

This is the \emph{random access} model for outputs that are too large to write down. After preprocessing, any requested position of the output is produced on demand, as in local computation algorithms introduced by Rubinfeld, Tamir, Vardi and Xie~\cite{RTVX11}, random access to grammar-compressed strings~\cite{BLRSSW15}, and random access (also they call it \emph{direct access}) to answers of database queries~\cite{CZBCKS22, CTGKR23}. In computer algebra, the closest relative is computing the $N$-th term of a linear recurrence sequence~\cite{fiduccia85,BM21}. A concrete instance arises in our setting. Lenstra's algorithm~\cite{lenstra99} deterministically finds the low-degree factors $f$ of a lacunary $h$, but not the cofactor $h/f$, which is typically dense; our algorithm provides random access to it.

The obstacles in achieving efficient random access to coefficients of $g$ are twofold. First, for an arbitrary high-order coefficient, it is not clear how to compute it efficiently using the traditional approaches such as long division, since the number of steps to reach that high-order coefficient can be expensive. Another natural approach is interpolation: since $g(\alpha) = h(\alpha)/f(\alpha)$ whenever $f(\alpha) \neq 0$, evaluations of $g$ are cheap (although over $\Z$ these values can be enormous), and one may hope to recover the coefficients from them. This may not work because $g$ can be of very high degree and dense as well, so we need about $\deg(g)$ many evaluations, which is inefficient. Moreover, even a single coefficient requires essentially the full interpolation. Second, it is not even clear how large the coefficients of $g$ can be, and whether they can be written down efficiently.

We circumvent these issues using the previous structural observation. The structure in \autoref{thm:informal1} already suggests the coefficients of $g$ to be a piecewise $\rev(f)$-recurrence sequence with at most $t$ pieces, and the break positions are known in advance, being exactly the exponents of $h$, which are part of the input. This structure on top of some existing ideas helps us to tackle high-order coefficient access efficiently. In order to handle the size of quotient coefficients, we prove a height bound on them whose exponent is tight. We state our next result as follows.

\begin{theorem}[Informal; see \autoref{thm:height},~\autoref{thm:query-direct},~ \autoref{thm:algo}~and~\autoref{prop:batch-query}] \label{thm:informal2}
Let $f,g,h\in\Z[x]$ be the polynomials as defined in \ref{par:prob-stmt}. Then, the polynomial $g$ may have exponentially many nonzero terms with the following properties,

\begin{enumerate}[label=\textup{(\roman*)}]
\item each coefficient of $g$ is bounded by polynomially many bits, $\norm{g}_{\infty}\le t\,\norm{h}_{\infty}(\deg h)^{d-1}$ where the exponent $d-1$ is tight;
\item given a position $N$, there is a deterministic algorithm that outputs the exact coefficient $g_{N}$, which runs in time polynomial in input size, independently of sparsity of $g$;

\item  $g$ is determined by the input together with $t$ \emph{windows}, each consisting of $d$ consecutive coefficients of $g$, and these can be computed in deterministic polynomial time;

\item any batch of coefficients $g_{N_{1}},\dots,g_{N_{M}}$ can be computed in deterministic polynomial time using the precomputed windows, and for $M=\Omega(\tau t^{2})$ the cost per coefficient is smaller by a factor $\tau t$ than computing each one separately.

\end{enumerate}
\end{theorem}

We note that the exact division result also extends to rational fields; see \autoref{rem:rationals}. To answer coefficient queries, we use a preprocessing step. We first compute the windows (\autoref{def:window}) as in item (iii) above. From these, any further coefficient is generated on demand using the linear recurrence, so the algorithm never computes the full quotient term-by-term. Its running time is independent of the sparsity of $g$, and it bypasses any need to bound that sparsity or to locate the nonzero terms of $g$, especially in the regime where the divisor degree is low, as in our case. If the queried indices happen to cover all of $g$, then we recover the full quotient polynomial. The windows do not speed up a single query, but they lower the cost per query for a batch of coefficients, and all queries can be answered in parallel.

We stress that, \autoref{thm:informal2} is specific to \emph{exact} division. The remainder of an inexact division can require exponentially many bits, as $x^{e}\bmod(x-2)=2^{e}$, which leads the quotient \textit{height} to be exponentially large as well. For exact division, Nahshon and Shpilka~\cite{ns24new} recently showed that the quotient height has polynomially many bits when the divisor is sparse, whereas the classical bounds are exponential in the input size. Their bound applies in our setting as well, since a dense degree-$d$ divisor is $(d+1)$-sparse; we prove a sharper bound for this case and show that its exponent is tight.

Divisibility testing is known to be solvable in polynomial time when the divisor has low degree, which is our case~\cite{lenstra99, roche2018}. However, it studies the remainder, not the quotient. Since we compute quotient coefficients, it is worth mentioning a related hardness result. Plaisted~\cite{plaisted84} showed that, deciding whether the constant term of the quotient is non-zero is NP-hard, when the sparse divisor has exponentially large degree, which need not divide the dividend. His reduction uses the coefficients of $1/f$, which also play a role in our algorithm. However, in our case $f$ is low-degree and the division is exact. Thus, the low-degree assumption on $f$ is not just a matter of convenience rather it makes the problem tractable.

\section{Proof Overview}\label{sec:proofideas}

We first explain the structural result and then turn to the exact lacunary division part. It is natural to ask when the product of a sparse and an arbitrary dense univariate polynomial can still be sparse. Suppose the coefficients of the dense polynomial $g=\sum_{i=0}^{D}g_{i}x^{i}$ come from a linear recurrence sequence $(a_{n})_{n\geq0}$, that is, $g_{i}=a_{k+i}$ for every $i\in\{0,1,\ldots,D\}$ and some $k\in\N$, and let $f$ be the reversal of the characteristic polynomial of $(a_n)$, of degree $d \ll D$. Then every coefficient of the product $fg$ in degrees $d$ to $D$ is exactly one instance of the recurrence, and hence vanishes. This is an elementary consequence of the classical correspondence between rational generating functions and linear recurrence sequences~\cite[Theorem~4.1.1]{Sta12}. Since $fg$ has degree $d+D$, at most $2d$ of its coefficients are nonzero, no matter how large $D$ is. When $g$ is a power series of the whole sequence, then $fg$ is a polynomial of degree less than $d$. Conversely, if $h$ has $t$ terms, then the coefficients of  polynomial $g$ follow the same $\rev(f)$-recurrence on each stretch between consecutive exponents of $h$. For a power series $g$, it is a linear combination of $t$ shifted copies of the coefficient sequence of $1/f$.

Next we discuss the computational part: computing the coefficients of the quotient $g$ efficiently assuming $f$ divides $h$. We show that every coefficient of $g$ can be computed deterministically in polynomial time without any dependence on sparsity of $g$. In order to do that, we first need to show, the coefficients of $g$ themselves are not too huge to express them efficiently, polynomially bounded in the input size. The bound of Nahshon and Shpilka~\cite{ns24new} already gives this, since our divisor is $(d+1)$-sparse. However, we prove a sharper bound for the dense-divisor regime, inspired by a work of Giorgi, Grenet and Perret~du~Cray~\cite[Lemma 2.12]{ggp21}, where they consider a forward-backward recursion approach to achieve the quotient height bound using the reversal trick. In our case, we use a modified version of it, which we explain below. 

Consider a polynomial $p \in \C[x]$ and a nonzero complex root $\alpha \in \C$, that factorizes as $p= (x-\alpha)q$ for some $q \in \C[x]$. It is not necessary to have $(x-\alpha)$ and $q$ co-prime. Therefore, given $p$ and a root of it $\alpha$, the aim is to understand how the coefficients of $q$ grow with respect to the input parameters, since $q$ is the quotient in the exact division of $p$ by $(x-\alpha)$.  Comparing coefficients of both sides in $p=(x-\alpha)q$ gives the relation $p_{j}=q_{j-1}-\alpha q_{j}$, where $p_j$ and $q_j$ are the $j$'th coefficient of $p$ and $q$ respectively. We can
solve this recursion in two directions: top to bottom or bottom to top. The equation $p_{j}=q_{j-1}-\alpha q_{j}$ can be rearranged to $q_{j-1}= p_j+\alpha q_j$ for top to bottom approach, since it computes $q_{j-1}$ using $q_j$ and other input information such as $p_j$ and $\alpha$. This gives for each $k \in \{0, \ldots,\deg{q}\}$, $q_{k}=\sum_{j>k}p_{j}\,\alpha^{\,j-k-1}$. Note when $|\alpha|>1$, then the intermediate expressions to compute $q_k$ can be huge since $k$ can be exponential in our lacunary setup, although the final value of $q_k$ could be polynomially bounded. Thus in order to avoid such a blow-up, when $|\alpha|>1$ we use the bottom to top approach of the same recursion $p_{j}=q_{j-1}-\alpha q_{j}$ to reformulate as $q_j=\frac{q_{j-1}-p_j}{\alpha}$. The bottom to top recursion is useful when $|\alpha|>1$, since it divides by $\alpha$ in each round, whereas in top to bottom recursion $\alpha$ gets multiplied, which is useful when $|\alpha| \leq 1$. Since every $\alpha \in \C$ satisfies $|\alpha|\le1$ or $|\alpha|\ge1$, one of the two shrinking direction always works. This gives $\norm{q}_{\infty}\le\norm{p}_{1}$. The freedom to pick the shrinking direction exists because of exact division. Next we explain how to use this idea to bound the quotient height for exact division. 

We think the divisor $f$ is given in its complete factorization form over complex and divide $h$ by each linear factor of $f$ iteratively one by one. We bound the coefficients of intermediate quotients iteratively using the above approach which ultimately leads to a bound on the coefficient of $g$ in $d$ many rounds. The first round uses the sparsity of $h$ through $\norm{h}_{1}\le t\norm{h}_{\infty}$ to bound the respective quotient coefficient and each later round pays a factor $\deg h$ because the intermediate quotient polynomials could be dense after the first round, ultimately giving $\norm{g}_\infty \leq t\norm{h}_{\infty}(\deg h)^{d-1}$. The family $(x^{D_{0}}-1)^{d}/(x-1)^{d}$, whose quotient can have coefficient of order roughly $D_{0}^{\,d-1}$, shows that the exponent $d-1$ is tight.

To compute the coefficients of $g$ algorithmically, we turn back to the structural result. Any high-order coefficient of $g$ can be expressed using the following relation by \autoref{thm:poly}
\[
  g_N = \sum_{j \,:\, m_j \le N} h_{m_j}\, u_{N-m_j},
\]
which is a sum of at most $t$ terms, where the $u_j$ are the coefficients of $1/f$. There are two efficiency issues. First, the $u_j$ can have high-order. Since they satisfy an order-$d$ linear recurrence, any $u_j$ can be reached in $O(\log j)$ polynomial operations of degree less than $d$~\cite{fiduccia85,BM21}. Second, the values $u_j$ can grow exponentially even though $g_N$ itself has polynomially many bits. To handle this, all arithmetic is done modulo polynomially many small primes, and $g_N$ is recovered by the Chinese remainder theorem. The quotient height bound guarantees that polynomially many primes suffice to recover $g_N$. To compute a batch of queries, we first compute the windows. For each exponent $m_j$ of $h$, the corresponding window consists of the $d$ consecutive coefficients of $g$ starting at $m_j$. Between consecutive exponents of $h$, the coefficients of $g$ satisfy the $\rev(f)$-recurrence. Thus, the window provides the initial $d$ values needed to generate the subsequent coefficients on demand.

\section{Related Work}\label{sec:related}

 \paragraph{Sparse polynomial factor structure.} A classical line of work, starting with R\'enyi~\cite{Ren47} and Erd\H{o}s~\cite{Erd49}, studies how the number of terms changes under taking powers and in particular they consider the square case. Schinzel~\cite{Sch87} studies this for all powers, and the bounds later improved by Schinzel and Zannier~\cite{Schzan09}. Zannier~\cite{Zan08} extended it to composition of sparse polynomials; see also Coppersmith and Davenport~\cite{Copdav91}. These results on sparsity does not seem to extend to the products of distinct polynomials. In a similar direction, von zur Gathen and Kaltofen~\cite[Example~5.1]{gathenkaltofen85} studied how dense a factor of a sparse polynomial can be. They gave an example of a polynomial with $2^n$ terms having an irreducible factor with $n^n$ terms. Whether a factor can be more than quasi-polynomially denser than the original polynomial remains open in characteristic $0$. Our structural result is related to this question. The dense factor we construct is a truncated recurrence sequence, and its multivariate version can be obtained by taking a tensor product of these univariate constructions, as described in~\autoref{sec:family}. This structure also shows why the tensor approach cannot give a better bound, and why a genuinely non-tensor construction is needed. The dual problem has also been studied by Giesbrecht, Roche and Tilak~\cite{GRT10}: given $f$, produce a sparse \emph{multiple} $h=fg$ of it. Their algorithm finds $h$ without computing the cofactor $g$.

\paragraph{Exact division and divisibility testing.}\label{sec:related-two}

Roche's survey~\cite{roche2018} states the exact division problem as its Open Problem~2: compute $g$ and $r$ with $h=gf+r$ in $\Otilde(T\log D)$ operations; and the decision problem as its Open Problem~3. In both cases, $T$ counts the number of terms in $h$, $f$, $g$ {and} $r$, so a dense quotient automatically scales the complexity bound. Giorgi, Grenet and Perret~du~Cray~\cite{ggp21} gave a randomized algorithm over integers for the exact case, based on sparse interpolation, with cost quasi-linear in the numbers of terms of the dividend, the divisor and the quotient, and Giorgi, Grenet, Perret~du~Cray and Roche~\cite{ggpr22} made it quasi-linear in their total bit size; both extend to several variables by Kronecker substitution. Divisibility testing is known to be solvable in polynomial time, whenever $\deg f$, or $\deg h-\deg f$, or the sparsity of the quotient is polynomially bounded; see~\cite{roche2018, ggp21}. For low-degree $f$ over a finite field, the classical algorithm reduces each $x^{m_i} \bmod f$ by repeated squaring and combines them to obtain the remainder, which has degree below $\deg f$~\cite{roche2018}. Over $\mathbb{Z}$ the remainder can have exponentially large coefficients (e.g.\ $x^e \bmod (x-2) = 2^e$), so working modulo a random prime only gives a randomized test. An efficient deterministic algorithm then follows from the work of Lenstra~\cite{lenstra99}, which generalizes a result of Cucker, Koiran and Smale~\cite{CKS99} to find all irreducible factors of degree at most $d$ of a lacunary polynomial together with their multiplicities.
In short, these approaches exploit the remainder without producing the quotient.

\paragraph{Hardness in lacunary regime.}\label{sec:related-hard}

Many decision problems for lacunary polynomials were known to be NP-hard over the integers due to Plaisted~\cite{plaisted77,plaisted84}. Then Grigoriev, Karpinski, and Odlyzko~\cite{gko96} showed that non-divisibility of sparse integer polynomials has short certificates under the Extended Riemann Hypothesis, which puts divisibility testing in coNP. Over $\mathbb{F}_q$, the analogous divisibility problem was recently shown to be coNP-hard under randomized reductions~\cite{cao2026sparse}. The result relevant to our setting is Plaisted's NP-hardness result for coefficient extraction~\cite[Theorem~6.1]{plaisted84}. In our setup, the problem is tractable, since the divisor has low degree along with the exact-division promise.

\paragraph{Height bounds.}
The height bound of the cofactor is studied in a classical line of work including Gel'fond~\cite{gelfond52}, Mahler~\cite{Mah62} and Mignotte~\cite{Mignotte74,Mignotte92}. These bounds are exponential in the degree, and Mignotte's is known to be essentially tight in general. When the quotient has few terms, better bounds are possible. Giorgi, Grenet and Perret~du~Cray~\cite{ggp21} give $\norm{g}_{\infty}\le\norm{h}_{\infty}\bigl(\norm{f}_{\infty}+1\bigr)^{(\norm{g}_{0}+1)/2}$ by induction on the division algorithm and using a forward-backward recursion, which we use as well. Nahshon and Shpilka improve their bound when the \emph{divisor} is sparse. They show that,
\[
  \norm{g}_{\infty}\leq \norm{g}_{2}\ \le\ \norm{h}_{1}\cdot
  \left(\Otilde\!\left(\frac{\norm{f}_{0}^{3}\,(\deg h)^{2}}{\sqrt{\deg f}}\right)
  \right)^{\norm{f}_{0}-1},
\]
where the exponent depends on the sparsity $\norm{f}_{0}$ of the divisor~\cite{ns24new}. They use this bound to obtain a quasi-linear time algorithm for exact division. Together with the interpolation algorithm of~\cite{ggpr22}, they also obtain a randomized algorithm for computing the quotient. 

These results consider the sparse high-degree-\emph{divisor} setting. Their running times depend on the sparsity $\norm{g}_{0}$ of the quotient, since they aim to compute the whole quotient. It is unclear whether they can compute a single high-order coefficient without first producing the rest of the quotient. Our algorithm addresses this. It computes arbitrary coefficients or a batch of coefficients, deterministically and efficiently, independently of the quotient sparsity. A dense degree-$d$ divisor is $(d+1)$-sparse, so the height bound of~\cite{ns24new} applies to our setting. Thus it already gives a polynomial bound in the lacunary input size. But its exponent is not optimal in our regime, whereas our bound has an elementary proof with tight exponent. Finally, the Kronecker reduction to multivariates in~\cite{ggp21,ggpr22} works because their cost depends on sparsity, which the Kronecker substitution preserves. Our running time depends on the degree of the dense divisor, thus it does not extend to multivariate setting using a similar approach.

\begin{remark}
    
\autoref{thm:informal2} does not imply any bound on the number of nonzero terms of $g$. Determining $\supp(g)$ would require locating the zeros of the piecewise recurrence sequences of~\autoref{thm:poly} over exponentially long ranges. This is a Skolem-type question that we avoid in this work.
\end{remark}

\iffalse
\section{Organization}\label{sec:organization}
\autoref{sec:char} proves the structural result on sparsity \autoref{thm:informal1} in both the forward and backward directions for the power-series and polynomial cases. \autoref{sec:height} proves the height bound of \autoref{thm:informal2} and shows its tightness of the exponent. We give an algorithm to compute the \emph{windows} efficiently in \autoref{sec:algo}. We later address single-coefficient and batch-coefficient computation of the quotient in the exact division case.
\fi

\section{Preliminaries}\label{sec:prelim}

Throughout, $\F$ is an arbitrary field and $\N$ denotes the set of natural numbers, including $0$. The results of \autoref{sec:char} hold over any $\F$; from \autoref{sec:exact-division} onwards we work over $\Z$. $\F[[x]]$ denotes the ring of formal power series over $\F$. The soft-\(O\) notation \(\widetilde{O}(m)\) denotes \(O(m\log^c m)\), where \(c\) is a constant.

\begin{definition}[Support, Sparsity and Height]\label{def:sparse}
For a power series or polynomial $p=\sum_n p_nx^n$, we define its
\emph{support} as $\supp(p)=\{n:p_n\neq0\}$ and its
\emph{sparsity} as $\spar(p):=|\supp(p)|=\|p\|_0$. We say that $p$ is
\emph{$t$-sparse} if $\spar(p)\le t$, that is, if
$p=\sum_{j=1}^{t}p_{m_j}x^{m_j}$, where the coefficients
$p_{m_j}$ are nonzero and the exponents $m_j$ are distinct.
For a polynomial $p=\sum_n p_nx^n$ with integer coefficients, its
\emph{height} is $\norm{p}_{\infty}=\max_n|p_n|$, and we write
$\norm{p}_{1}=\sum_n|p_n|$. We denote the leading coefficient of
$p$ by $\lc(p)$. A polynomial is called \emph{primitive} if the
greatest common divisor of its coefficients is $1$.
\end{definition}

\subsection{Computer Algebra Tools}\label{sec:prelim-rec}
We recall some standard facts that will be used throughout; most of these can be found in~\cite{gathenbook03}. 
\begin{definition}\label{def:recurrence}

A sequence $(a_n)_{n\ge0}$ over $\F$ is said to
\emph{satisfy a homogeneous linear recurrence of order $d$} if
there exist $r_1,\dots,r_d\in\F$, with $r_d\neq0$, such that
\[
a_n=r_1a_{n-1}+r_2a_{n-2}+\cdots+r_da_{n-d}
\qquad\text{for all }n\ge d.
\]
The polynomial
\[
x^d-r_1x^{d-1}-\cdots-r_d
\]
is called the \emph{characteristic polynomial} of the recurrence.
\end{definition}

We consider $a_k=0$ for $k<0$. The first $d$ values
$a_0,\dots,a_{d-1}$ can be chosen arbitrarily, and the recurrence
then determines all subsequent values.
For a polynomial $p(x)=\sum_{i=0}^d p_ix^i$ of degree $d$, we
define its \emph{reverse} as
\[
\rev(p)(x)=x^dp(1/x)
=p_0x^d+p_1x^{d-1}+\cdots+p_d.
\]

We use $(a_n)_{n\ge0}$, or simply $(a_n)$, to denote a sequence,
and $a_n$ for its $n$-th entry.

%\subsection{Computer Algebra Tools}\label{sec:tools}

\begin{lemma}\label{lem:inverse}
A power series $p(x)=\sum_{n\ge0}p_nx^n\in\F[[x]]$ has an inverse $q(x)\in\F[[x]]$ if and only if its constant term $p_0$ is nonzero, and in that case the inverse is unique.
\end{lemma}

\begin{lemma}[{\cite[Theorem~4.1.1]{Sta12}}]\label{lem:inverse-recurrence}
Given a polynomial $p(x)=\sum_{i=0}^{d}p_ix^i\in\F[x]$ of degree $d$ with $p_0\neq0$, the coefficient sequence of the inverse $1/p\in\F[[x]]$ satisfies a linear recurrence with characteristic polynomial $\mathrm{rev}(p)$.
\end{lemma}
We say the coefficient sequence $(q_n)$ of $1/p$ is a $\mathrm{rev}(p)$-recurrence.

\paragraph{Companion matrix.}\label{par:companion-matrix}
Let $f=\sum_{i=0}^{d}f_ix^i\in\F[x]$ with $f_0\neq0$, and let $(u_n)_{n\ge0}$ be the coefficient sequence of $1/f$, with $u_n=0$ for $n<0$. For $k\in\Z$ let $v_k=(u_k,u_{k+1},\dots,u_{k+d-1})^{\top}$ be the state vector. The recurrence gives $v_{k+1}=Cv_k$ for the companion matrix

\[
C=\begin{pmatrix}
0 & 1 & 0 & \cdots & 0\\
0 & 0 & 1 & \cdots & 0\\
\vdots & & & \ddots & \vdots\\
0 & 0 & 0 & \cdots & 1\\
-f_{d}/f_{0} & -f_{d-1}/f_{0} & \cdots & -f_{2}/f_{0} & -f_{1}/f_{0}
\end{pmatrix}.
\]
and hence $v_k=C^kv_0$ for $k\ge0$.

\begin{lemma}[Newton iteration]\label{lem:init-values}
Let $f=\sum_{i=0}^{d}f_ix^i\in\F[x]$ with $f_0\neq0$. The first $2d-1$ coefficients $u_0,\dots,u_{2d-2}$ of $1/f\in\F[[x]]$ can be computed in $\widetilde O(d)$ operations in $\F$.
\end{lemma}

\begin{proposition}[{\cite{fiduccia85,BM21}}]\label{lem:evalcost}
Let $f\in\F[x]$ with $\deg f=d$ and $f_0\neq0$, and let $k\in\Z$. If $k<d$, the state vector $v_k$ is read off from $u_0,\dots,u_{2d-2}$; otherwise $v_k$ can be computed in $\widetilde O(d\log k)$ operations in $\F$.
\end{proposition}
This follows by computing $x^k \bmod \mathrm{rev}(f)$ by repeated squaring and combining its coefficients with $u_0,\dots,u_{2d-2}$ by a work of Fiduccia~\cite{fiduccia85}; Bostan and Mori~\cite{BM21} give a simpler algorithm with a better constant.

\begin{lemma}\label{lem:reduction-cost}
Let $f,h\in\Z[x]$ be as in \autoref{par:prob-stmt}, with $\max\{\|f\|_\infty,\|h\|_\infty\}\le 2^{\tau}$, $\deg f=d$, and $h$ having $t$ terms. For a prime $p$, the reductions $f \bmod p$ and $h \bmod p$ can be computed in $\widetilde O\big((d+t)(\tau+\log p)\big)$ bit operations.
\end{lemma}

\begin{theorem}[Chinese Remainder Theorem]\label{thm:crt}
For distinct primes $p_1,\dots,p_k$ and integers $e_1,\dots,e_k$ with $0\le e_i<p_i$, there is a unique integer $0\le E<p_1p_2\cdots p_k$ such that $E\equiv e_i \pmod{p_i}$ for all $i$. Given $(e_1,\dots,e_k)$, $E$ can be computed in $\widetilde O\big(\sum_i\log p_i\big)$ bit operations.
\end{theorem}
When many integers are reconstructed from residues modulo the same primes, as for the $td$ window entries in \autoref{alg:main}, the reconstructions can be performed simultaneously~\cite{DGLS18}.

\section{Main Results}
We divide the main results into two parts. The first part describes the structure of sparse products and the second part uses this structure to compute the quotient coefficients for exact division. 

\subsection{Structure of Sparse Products}\label{sec:char}

Throughout the subsection we work over an arbitrary field $\mathbb{F}$. Let $f,g\in\F[x]$ be univariates with $\deg f=d$ and $f(0)\neq0$. We describe the structure of $g$ when their product $h=fg$ is sparse even though $g$ is an arbitrarily dense polynomial with degree $D\gg d$. 

\subsubsection{Sparse Products from Linear Recurrences}
We first explain the forward direction. Suppose the coefficients of $g$ come from a linear recurrence sequence $(a_{n})$ whose characteristic polynomial is $\rev(f)$; what can be said about the product $fg$? The precise statement is as follows.

\begin{theorem}\label{thm:forward}
Let $\F$ be a field and $f=\sum_{i=0}^df_ix^i \in \F[x]$ be a degree $d$ polynomial with $f_0,f_d \neq 0$. Suppose $(a_{n})$ satisfies the $\rev(f)$-recurrence and
$g=\sum_{n=0}^{D}a_{n}x^{n}$ with $D\ge d$. Their product $h=fg$
 can have sparsity at most $2d$. 
\end{theorem}

\begin{proof}
The indices $n,n-1,\dots,n-d$ lie in the range  $[0,D]$ for $d\le n\le D$. Therefore, the
convolution
\[
h_{n}=f_{0}a_{n}+f_{1}a_{n-1}+\cdots+f_{d}a_{n-d}
\]
is the $\rev(f)$-recurrence sum, hence $h_{n}=0$. This kills every coefficient in the middle range $d\le n\le D$. At the two ends, $0\le n\le d-1$ and $D+1\le n\le D+d$, the convolution is truncated, since $a_m=0$ for $m<0$ or $m>D$, so $h_n$ need not vanish. Note $h_n=0$ for $n>D+d$ as $\deg h\le D+d$. Therefore, the nonzero coefficients of $h$ can lie in $\{0,\dots,d-1\}\cup\{D+1,\dots,D+d\}$, that is at most $2d$ of them.
\end{proof}

Note that the product sparsity bound depends on the \emph{degree} of $f$, and is independent of $D$. The example~\eqref{eq:gp} corresponds to the case $d=1$, where the recurrence is $a_{n}=a_{n-1}$, and the truncated polynomial is $g=1+x+\cdots+x^{D}$. The two allowed
index blocks are $\{0\}$ and $\{D+1\}$, matching $1-x^{D+1}$.

\subsubsection{An Infinite Family}\label{sec:family}

\autoref{thm:forward} explains beyond the geometric-progression example in \eqref{eq:gp} and it provides a general mechanism to construct an entire family. Consider a polynomial $\mu\in\F[x]$ of degree $d$ with $\mu(0)\neq0$, and let $(a_{n})$ be a linear recurrence sequence  generated using the characteristic polynomial $\mu$ and any $d$ many initial values over $\F$. Set $f=\rev(\mu)$. Truncate $(a_{n})$ at any $D\gg d$ such that $g=\sum_{n=0}^{D}a_{n}x^{n}$ is a dense polynomial, and \autoref{thm:forward} guarantees that $h=fg$ has at most $2d$ nonzero terms irrespective of the large value of $D$.

\begin{example}[Fibonacci]\label{ex:fib}
The Fibonacci recurrence $F_n=F_{n-1}+F_{n-2}$ with $F_{0}=F_{1}=1$ has
characteristic polynomial $\mu(x)=x^{2}-x-1$. Its reverse is
$\rev(\mu)=1-x-x^{2}$, and we set $f= \rev(\mu)$ to invoke \autoref{thm:forward}. Let
\[
g=\sum_{n=0}^{D}F_{n}x^{n}=1+x+2x^{2}+3x^{3}+5x^{4}+\cdots+F_{D}x^{D}.
\]
Then $h=fg=(1-x-x^{2})g$ has $\supp(h)\subseteq\{0,1\}\cup\{D+1,D+2\}$ from \autoref{thm:forward}, so
$\spar(h)\le4$. For example, when $D=10$, $g$ has sparsity $11$ and the product $fg$
\[
h=fg=1-144\,x^{11}-89\,x^{12},
\]
with support $\{0,11,12\}\subset\{0,1\}\cup\{11,12\}$ is a $3$-sparse polynomial.  
\end{example}

Tensoring $k$ independent copies of the above construction over fresh formal variables gives a multivariate polynomial
\[
H(x_{1},\dots,x_{k})=\prod_{i=1}^{k}h(x_{i}),
\]
with $S:=\spar(H)\le(2d)^{k}$, while its factor $\prod_{i=1}^{k}g(x_{i})$ has $(D+1)^{k}=\Theta(D^{k})$ terms and degree $kD$, since there can be no cancellation as the variables are distinct. Measuring the density of the factor against the sparsity of $H$,
\[
\frac{\log\bigl(\spar(\text{factor})\bigr)}{\log S}
=\frac{k\log(D+1)}{k\log(2d)}
\approx\frac{\log_{2}D}{1+\log_{2}d},
\]
so the factor has sparsity about $S^{\log_{2}D/(1+\log_{2}d)}$.

We do not know whether this tensor construction is the best possible way to obtain a dense factor. But, among constructions of tensor type, it is optimal in the following sense. If $H=\prod_{i}H_{i}$ with the $H_{i}$ in disjoint variable sets, then the factor density, $\log(\spar(\text{factor}))/\log(\spar(H))$ of $H$ is a weighted average of the individual factor densities of $H_i$'s, hence is at most the largest of them. Beating the bound therefore requires a genuinely coupled, non-tensor type construction, and whether one exists is open. We note that the construction above is characteristic-independent, but over fields of positive characteristic can have special cases in which the dense factor can be far denser; see~\cite[Example 4.7]{BSV20}.

\subsubsection{Piecewise Recurrence}\label{sec:backward}

We now consider the other direction. Suppose we are given that the product $h=fg$ is $t$-sparse, and we ask what this enforces on $g$, assuming $g$ is a power series. The next theorem shows that $g$ is a linear combination of $t$ shifted copies of the coefficient sequence of $1/f$. The polynomial case for $g$ is handled in \autoref{thm:poly}.
    
\begin{theorem}\label{thm:powerseries}
Let $\F$ be a field, $f\in\F[x]$ with $\deg f=d$, $f_{0}\neq0$, $f_{d}\neq0$,
and let $(u_{n})_{n \ge 0}$ be the coefficient sequence of $1/f$. For power series
$g=\sum_{n\ge0}g_{n}x^{n}\in\F[[x]]$ and an integer $t\ge0$, the following
are equivalent. 
\begin{enumerate}
\item[\textup{(i)}] $h=\sum_{j=1}^th_{m_j}x^{m_j}$ is a polynomial with exactly $t$ nonzero terms, where $0\le m_{1}<\cdots<m_{t}$ and $h=fg$.

\item[\textup{(ii)}] $g$ is a linear combination of $t$ shifted copies of
$1/f$. 
\[
g=\sum_{j=1}^{t} h_{m_j}\,\frac{x^{m_{j}}}{f}
\qquad\text{equivalently}\qquad
g_{n}=\sum_{j=1}^{t} h_{m_j}\,u_{\,n-m_{j}}\ \ (n\ge0),
\]
where $(u_{\,n-m_{j}})$ is a shifted recurrence of $(u_n)$ that goes from $n \geq m_j$  and $u_{k}=0$ for $k<0$.
\item[\textup{(iii)}] $(g_{n}):=(g_0,g_1, \ldots)$ satisfies the $\rev(f)$-recurrence
at every index $n\ge0$ except exactly at $t$ non-zero exponents of $h$ at $m_1, m_2, \ldots, m_t$.
\end{enumerate}

\end{theorem}

\begin{proof}

\textup{(i)}$\Rightarrow$\textup{(ii)}. Since $f_{0}\neq0$,
from \autoref{lem:inverse} we have $1/f=\sum_{n}u_{n}x^{n}$. Thus,
\[
g=\frac{h}{f}=\Bigl(\sum_{j=1}^{t}h_{m_j}x^{m_{j}}\Bigr)
\Bigl(\sum_{n\ge0}u_{n}x^{n}\Bigr)=\sum_{j=1}^{t} h_{m_j}\bigl(\sum_{n\ge0} u_{\,n-m_{j}}\,x^{n}\bigr).
\]
The coefficient of $x^{n}$ is $g_{n}=\sum_{j}h_{m_j}u_{n-m_{j}}$, which shows $g$ as a linear combination of the shifted copies $(u_{\,n-m_{j}})_{n\ge0}$ of $(u_{n})$.
\medskip

\textup{(ii)}$\Rightarrow$\textup{(i)}. Conversely, if
$g_{n}=\sum_{j=1}^th_{m_j}u_{n-m_{j}}$ for all $n$, then
$g=\sum_{j=1}^th_{m_j}x^{m_{j}}/f$ and hence
$fg=\sum_{j}h_{m_j}x^{m_{j}}=h$, with exactly $t$ nonzero terms, since the coefficients $h_{m_j}$ are nonzero and the exponents $m_j$ are distinct.
\medskip

\textup{(i)}$\Leftrightarrow$\textup{(iii)}. $\supp(h)=\{n: \sum_{i=0}^nf_ig_{n-i}\neq0\}$. So $h$ is a polynomial with exactly $t$ nonzero terms if and only if $(g_{n})$ does not satisfy the $\rev(f)$-recurrence at exactly those $t$ indices. 

\end{proof}

\begin{example}\label{ex:series}
Let $f=1-x$ and $h=x^{2}+x^{5}$, so that $g=h/f$ is a power series. Here
$d=1$, $u_{n}=1$ for all $n\ge0$, and \autoref{thm:powerseries} gives
\[
g=\frac{x^{2}+x^{5}}{1-x},\qquad
g_{n}=u_{n-2}+u_{n-5}=
\begin{cases}
0,&n<2,\\
1,&2\le n\le4,\\
2,&n\ge5,
\end{cases}
\]
that is $(g_{n})=(0,0,1,1,1,2,2,2,\dots)$. The $\rev(f)$-recurrence here is $g_{n}-g_{n-1}=0$, and indeed the differences $g_{n}-g_{n-1}$ vanish at every index except $n=2$ and $n=5$, where they equal to $1$. These are exactly the  exponents of $h$ as \autoref{thm:powerseries}(iii) states.
\end{example}

\subsubsection{The Polynomial Case}\label{sec:polycase}

\autoref{thm:powerseries} treats the case when $g$ is a power series. When $g$ is a polynomial of degree $D \gg d$, the identity $g_n = \sum_j h_{m_j}u_{n-m_j}$ still holds at every $n$, but it writes the finite polynomial $g$ as a combination of the infinite power series $x^{m_j}/f$. For example, with $f = 1-x$ and $h = 1-x^{D+1}$,
\[
  g = \frac{1}{1-x} - \frac{x^{D+1}}{1-x} = \big(1+x+x^2+\cdots\big) - \big(x^{D+1}+x^{D+2}+\cdots\big),
\]
and the two series cancel term by term from degree $D+1$ onwards, resulting $g = 1+x+\cdots+x^D$. Therefore, rather than describing $g$ through infinite power series, we work with its coefficients directly. The following theorem makes it precise.

\begin{theorem}\label{thm:poly}
Let $f,g\in\F[x]$ with $\deg f=d$, $f_{0},f_{d}\neq0$, $\deg g=D$, and write $h=fg=\sum_{j=1}^{t}h_{m_j}x^{m_{j}}$ where $0\le m_{1}<\cdots<m_{t}$. Let $(u_{n})_{n \ge 0}$ be the coefficient sequence of $1/f$. Then the coefficients  of $g$ satisfy the $\rev(f)$--recurrence at every index $n \in \mathbb{N}$ except the exponents $m_{1},\dots,m_{t}$ of $h$. Consequently,
\begin{enumerate}
\item[\textup{(i)}] \emph{(Piecewise structure.)} Between any two consecutive exponents of $h$, the coefficients of $g$ follow the same $\rev(f)$-recurrence. More precisely, for $m_k\le n<m_{k+1}$,

$$
g_n=\sum_{j=1}^{k} h_{m_j}\,u_{n-m_j}.
$$

Thus, the recurrence changes only at the exponents $m_j$, giving a total of $t$ switch points.

\item[\textup{(ii)}] \emph{(Sparsity bounds.)} Let $r$ be the number of exponents of $h$ in the range $[d,D]$. Then
\[
r\ \le\ \spar(h)\ \le\ 2d+r .
\]

\end{enumerate}
\end{theorem}

\begin{proof}
Since $h=fg$, the coefficient identity gives $\sum_{i=0}^{n}f_{i}g_{n-i}=h_{n}$ for every $n$, which equals $h_{m_{j}}$ at $n=m_{j}$ and $0$ at every other index. So $(g_{n})$ satisfies the recurrence with characteristic polynomial $\rev(f)$ at every index except at $m_{1},\dots,m_{t}$.

(i) Fix a gap $m_{k} \leq n<m_{k+1}$ between two consecutive exponents of $h$. The exponents contributing
to $g_n$ are exactly those with $m_{j}\le m_{k}$.
\autoref{thm:powerseries} gives
$$g_{n}=\sum_{j=1}^{t}h_{m_j}u_{\,n-m_{j}}$$ for every $n$. Since $u_{\,n-m_{j}}=0$ when $m_{j}>n$, only the first $k$ terms survive in the range $m_{k}\le n<m_{k+1}$. Thus, $g_{n}=\sum_{j=1}^{k}h_{m_j}u_{\,n-m_{j}}$. Each shifted sequence $(u_{n-m_j})$ satisfies the $\rev(f)$-recurrence for $n>m_j$, similar to $(u_n)$. Their linear combination $(g_n)$ then satisfies the same recurrence throughout the gap $m_k\le n<m_{k+1}$. A new shifted sequence activates only when $n$ reaches an exponent $m_{j}$. Therefore, the recurrence can change only at the $t$ exponents $m_{1},\dots,m_{t}$.
\medskip

(ii) The nonzero terms of $h$ occur only at the indices $m_j$. Exactly $r$ of these indices lie in $[d,D]$. The remaining terms can only occur in $[0,d)$ or $(D,D+d]$, with at most $d$ in each range. Hence, $r\le \spar(h)\le d+r+d=2d+r$. It follows that $\spar(h)=O(d)$ if and only if $r=O(d)$.

\end{proof}

\autoref{thm:forward} is the special case of part~(ii) when $r=0$. A single recurrence sequence has no break inside it, and the product collapses to its at most $2d$ boundary terms. Together, \autoref{thm:forward},~\autoref{thm:powerseries} and~\autoref{thm:poly} establish \autoref{thm:informal1}.

\begin{example}\label{ex:period2}
Let $f=1-x^{2}$, so $d=2$, $\rev(f)=x^{2}-1$, and the recurrence is
$a_{n}=a_{n-2}$. Here, $1/f=1+x^{2}+x^{4}+\cdots$, so $u_{n}=1$ for even $n$ and $u_{n}=0$ for odd $n$. Take $g=1+x+x^{2}+x^{3}$, whose coefficient sequence $(1,1,1,1)$ satisfies $a_{n}=a_{n-2}$ for $n=2,3$ before truncation. Then
\[
h=(1-x^{2})(1+x+x^{2}+x^{3})=1+x-x^{4}-x^{5}.
\]
In this case, $D=3$ and $D+d=5$. The support lies in $\{0,1\}\cup\{4,5\}$, as proven in \autoref{thm:forward}. The recurrence fails exactly at these four indices, as can be seen from $$a_n - a_{n-2}=(1,1,0,0,-1,-1,0,0,\dots).$$ The first two indices, $0$ and $1$, are the switch points of the recurrence for $g$. The other two, $4$ and $5$, arise from the truncation at degree $D=3$. 
By Theorem~\ref{thm:poly}(i), $g_0 = u_0 = 1$ and $g_n = u_n + u_{n-1} = 1$ for $1 \le n \le 3$.
\end{example}

\subsection{Lacunary Exact Division} \label{sec:exact-division}
We now work over $\Z$ and in the lacunary regime as discussed in \autoref{par:prob-stmt}. We first prove the quotient height bound and then use it for computing arbitrary coefficients.
\subsubsection{Quotient Height Bound}\label{sec:height}

%\paragraph{Dividing by one linear factor}\label{sec:height-lemma}

The quotient height bound technique is inspired by \cite[Lemma 2.12]{ggp21} and based on one elementary idea about division by a single linear factor.  Let $p\in\C[x]$ be a monic polynomial and let $\alpha\in\C$ be a nonzero root of $p$, so that $p=(x-\alpha)q$ for a polynomial $q$. Comparing coefficients of $x^{j}$ on
both sides gives the single relation \begin{equation}\label{eq:onefactor}
p_{j}=q_{j-1}-\alpha\,q_{j}\qquad\text{for all }j,
\end{equation}
with the convention that $q_{j}=0$ outside the range $[0,\deg p-1]$. The above equation can be solved for $q$ in two different directions, either downward or upward. 

Solving~\eqref{eq:onefactor} for the lower-indexed unknown
$q_{j-1}=p_{j}+\alpha q_{j}$, which runs downwards from the top, starting
at $q_{\deg p-1}=p_{\deg p}$. Expanding the recursion gives
\begin{equation}\label{eq:topdown}
q_{k}=\sum_{k<j}p_{j}\,\alpha^{\,j-k-1},
\end{equation}
in which every exponent of $\alpha$ is nonnegative. Solving instead for the
higher-indexed unknown gives $q_{j}=(q_{j-1}-p_{j})/\alpha$, which runs
upwards from the bottom, starting at $q_{0}=-p_{0}/\alpha$; this requires
$\alpha\neq0$. Expanding the recursion gives
\begin{equation}\label{eq:bottomup}
q_{k}=-\sum_{k\ge j}p_{j}\,\alpha^{\,j-k-1},
\end{equation}
in which every exponent of $\alpha$ is $\le-1$.

\begin{lemma}\label{lem:oneroot}
Let $p\in\C[x]$ with $p(\alpha)=0$ and $\alpha\neq0$, and let
$q=p/(x-\alpha)$. Then
\[
\norm{q}_{\infty}\le\norm{p}_{1}.
\]
\end{lemma}

\begin{proof}
Because the division is exact, equations~\eqref{eq:topdown}
and~\eqref{eq:bottomup} describe the same polynomial $q$ and both are valid
expressions for its coefficients. We choose whichever is suitable depending on the magnitude of $\alpha$ for quotient height bound. When $|\alpha|\le1$, use~\eqref{eq:topdown}. Every exponent of $\alpha$
occurring there is nonnegative, so $|\alpha|^{\,j-k-1}\le1$ for $j > k$, thus
\[
|q_{k}|\le\sum_{j>k}|p_{j}|\le\sum_{j}|p_{j}|=\norm{p}_{1}.
\]
Otherwise for $|\alpha|\ge1$, use~\eqref{eq:bottomup}. Every exponent of $\alpha$ occurring there is  at most $-1$, so again $|\alpha|^{\,j-k-1}\le1$ for $j \le k$, thus $|q_{k}|\le\sum_{j\le k}|p_{j}|\le\norm{p}_{1}$. So one of the two recursion is always available, and in either case $|q_{k}|\le\norm{p}_{1}$ for every $k$.
\end{proof}

%\subsection{The height bound}\label{sec:height-thm}

\begin{theorem}[Quotient height]\label{thm:height}
Let $h\in\Z[x]$ have $t$ nonzero terms, degree $\deg h\ge1$ and height
$\norm{h}_{\infty}$, and let $f\in\Z[x]$ be primitive of degree $d\ge1$ with
$f(0)\neq 0$ and $f\mid h$. Then $g=h/f\in\Z[x]$ satisfies
\[
\norm{g}_{\infty}\;\le\;t\,\norm{h}_{\infty}\,(\deg h)^{\,d-1},
\]
which implies, 
\[
\log_{2}\norm{g}_{\infty}\;\le\;\tau+\log_{2}t+(d-1)\,\ell,
\] so the quotient height is polynomial in the input size.
\end{theorem}

\begin{proof}
Consider the factoring of $f$ over $\C$ as
\[
f=\lc(f)\,(x-\alpha_{1})(x-\alpha_{2})\cdots(x-\alpha_{d}),
\]
with the nonzero roots listed with multiplicity in any order. Since $f(0)\neq0$, none of the roots $\alpha_i$ is zero. Now we apply \autoref{lem:oneroot} at each step. Let
\[
p^{(0)}:=h,\qquad
p^{(i)}:=\frac{p^{(i-1)}}{x-\alpha_{i}}\quad(1\le i\le d),
\]
so that $p^{(d)}=\lc(f)\cdot g$. Since each division is exact: $p^{(i-1)}$ is
divisible by $(x-\alpha_{i})\cdots(x-\alpha_{d})$, because $h$ is divisible
by $f$. Now apply \autoref{lem:oneroot} at each step. At the first step,
\[
\norm{p^{(1)}}_{\infty}\le\norm{p^{(0)}}_{1}=\norm{h}_{1}
\le t\,\norm{h}_{\infty}.
\]
This is the only step at which the sparsity of $h$ is used. At each later step the intermediate polynomial need not be sparse, so we use
$\norm{p}_{1}\le(\deg p+1)\norm{p}_{\infty}$; and since $\deg p^{(i)}\le\deg h$ for every $i$, this gives
\[
\norm{p^{(i+1)}}_{\infty}\le\norm{p^{(i)}}_{1}
\le(\deg h)\,\norm{p^{(i)}}_{\infty}\qquad(1\le i\le d-1).
\]
Combining the first step with the remaining $d-1$ steps,
\[
\norm{p^{(d)}}_{\infty}\le t\,\norm{h}_{\infty}\,(\deg h)^{\,d-1}.
\]
Finally $g=p^{(d)}/\lc(f)$, and $|\lc(f)|\ge1$ because $f\in\Z[x]$, which implies $\norm{g}_{\infty}\;\le\;t\,\norm{h}_{\infty}\,(\deg h)^{\,d-1}$. Thus, the height bound is polynomial in the lacunary input size.
\end{proof}

 Observe also that no property of the roots is used beyond their magnitude property $|\alpha|\le1$ or $|\alpha|\ge1$. In particular roots on the unit circle, and repeated roots require no special treatment. Moreover, we never need these roots explicitly and only use it in the height argument. Next we show an example that matches the exponent of our height bound.

\paragraph{Tightness of the height bound.}\label{ex:sharp}
Let $D_{0}\ge1$ and $d\ge1$, and take
\[
h=(x^{D_{0}}-1)^{d},\qquad f=(x-1)^{d},
\]
so that $h$ has $t=d+1$ terms by the binomial theorem, $\norm{h}_{\infty}$ is
bounded in terms of $d$ alone, and $\deg h=dD_{0}$. The quotient is
\[
g=\bigl(1+x+\cdots+x^{D_{0}-1}\bigr)^{d},
\]
whose coefficient at exponent $m$ counts the number of ways to write
$m=k_{1}+\cdots+k_{d}$ with each $k_{i}\in\{0,\dots,D_{0}-1\}$. There are
$D_{0}^{d}$ such tuples in total, spread over about $d(D_{0}-1)+1$ possible values
of $m$, so the largest coefficient is $\Omega_{d}(D_{0}^{\,d-1})$. This matches the upper bound given in \autoref{thm:height}. Hence $\norm{g}_{\infty} = \Theta_d\big((\deg h)^{d-1}\big)$, and the exponent $d-1$ in \autoref{thm:height} is tight.

\begin{remark}[Nahshon-Shpilka Bound] \label{rem:height-bound}
Our main theorems also follow from the bound of Nahshon and Shpilka~\cite{ns24new}, with slightly worse parameters. We use~\autoref{thm:height} because its exponent is tight.
\end{remark}

%\end{remark}

\subsection{Computing Quotient Coefficients}\label{sec:algo}
By \autoref{thm:poly} the coefficients of $g$ are given by
\begin{equation}\label{eq:convolution}
g_{N}=\sum_{m_j\in \supp(h),\ m_j\le N}h_{m_j}\,u_{N-m_j},
\qquad\text{where}\quad \frac{1}{f}=\sum_{j\ge0}u_{j}x^{j},
\end{equation}

a sum of at most $t$ terms. The indices $N-m_j$ can be exponentially large, so we compute each $u_{N-m_j}$ by \autoref{lem:evalcost} from $u_0,\dots,u_{2d-2}$, which are in turn computed using \autoref{lem:init-values}. The value of $u_k$ can be exponentially large, so we use a suitable modular approach to reconstruct $g_N$ using Chinese remaindering. The selection of primes is as explained below.

\paragraph*{Selection of primes.}\label{sec:algo-primes}

Since we know that $g_N$ has at most $B := \lceil\tau+\log_{2}t+(d-1)\,\ell\,\rceil$ bits from \autoref{thm:height}, we can compute its modular values \[g_N^i := g_N \bmod p_i,\qquad i\in[s],\] for a collection of primes $p_1,\ldots,p_s$ whose product exceeds $2^{B+1}$, which suffices for Chinese remainder reconstruction\footnote{We need the symmetric (signed) version of the Chinese remainder theorem for which we take $2^{B+1}$.} of $g_N$. An upper bound on $s$ is $B+1$, and considering the first $B+1$ primes, each of these has size $O(\log B)$ bits by the prime number theorem.

A minor subtlety is, we also need to ensure that none of the chosen primes divide $f_0$, as computing $1/f$ modulo $p$ using \autoref{lem:init-values} involves a division by $f_0$, 

\begin{equation}\label{eq:initwindow}
u_{0}=f_{0}^{-1},\qquad
u_{k}=-f_{0}^{-1}\!\!\sum_{r=1}^{\min(k,d)}f_{r}\,u_{k-r}\qquad(k\ge1).
\end{equation}

Since $f_0$ is represented using $\tau$ bits, it has at most $\tau$ distinct prime divisors. Thus, among any collection of $s+\tau$ primes, at most $\tau$ can divide $f_0$, leaving at least $s$ \emph{good} primes, i.e., primes that do not divide $f_0$. We therefore consider the first $s+\tau$ primes, ensuring that sufficiently many good primes are available to reconstruct the integer solution from its residues.

\subsubsection{Window Computation}\label{sec:rep}

As in \autoref{thm:poly}, $\supp(h)=\{m_{1}<m_{2}<\cdots<m_{t}\}$,
where $m_{t}=\deg h$. 
\begin{definition}[Windows]\label{def:window}
For $i=1,\dots,t$, we define windows
\[
V_{i}:=\bigl(g_{m_{i}},\,g_{m_{i}+1},\,\dots,\,g_{m_{i}+d-1}\bigr)\in\Z^{d},
\]
with entries of negative index read as $0$. We call the tuple
$\bigl(f,\,h,\,V_{1},\dots,V_{t}\bigr)$ the \emph{windowed representation}
of $g$.
\end{definition}

The windows are useful for the following reason. By \autoref{thm:poly}~(i), on each gap between consecutive exponents the coefficients of $g$ satisfy a linear recurrence with characteristic polynomial $\rev(f)$. Hence, the window anchored at $m_{i}$ acts as the initial state vector with $d$ values, thus can be applied to a companion matrix defined in ~\autoref{par:companion-matrix}. Thus, to compute any coefficient $g_N$ where $m_i \leq N< m_{i+1}$, use the window $V_i$ and the companion matrix powering to obtain $g_N$ efficiently.

\begin{theorem}[Deterministic windows computation]\label{thm:algo}
Let $f,h$ be as in \autoref{par:prob-stmt}, with the promise
$f\mid h$. \autoref{alg:main} computes the windows $V_{1},\dots,V_{t}$
deterministically using $\Otilde\bigl(B\,\tau d\,t^{2}\,\ell\bigr)$
many bit operations, where $B=\lceil\tau+\log_{2}t+(d-1)\ell\rceil$. 
\end{theorem}

\begin{algorithm}[t]
\caption{Computing windows of $g=h/f$}\label{alg:main}
\begin{algorithmic}[1]
\Require $f\in\Z[x]$ dense, primitive, $\deg f=d$, $f(0) \neq 0$;
         $h\in\Z[x]$ lacunary with $t$ terms, $\max\{\norm{h}_{\infty}, \norm{f}_{\infty}\} \le2^{\tau}$,
         $\deg h<2^{\ell}$; the promise $f\mid h$. \vspace{2mm}
\Ensure The windows $V_{1},\dots,V_{t}$ of \autoref{def:window}. 
\vspace{2mm}
\State $B\gets\lceil\tau+\log_{2}t+(d-1)\ell\rceil$
   \Comment{height ceiling, \ref{thm:height}}
\State $\{m_{1}<\dots<m_{t}\}\gets\supp(h)$
\State use \textit{good} primes $p_{1},\dots,p_{s}$ where
   $P:=\prod_{i=1}^sp_{i}>2^{B+1}$ \Comment{$p$ is good prime if $p\nmid f_{0}$}
\ForAll{good primes $p$}
  \State compute $f\pmod p$, $h\pmod p$, and $u_{0},\dots,u_{2d-2}\pmod p$ \Comment{\ref{lem:reduction-cost},~\ref{lem:init-values}}
  \ForAll{$i=1,\dots,t$}
     \State $\gamma  \gets(0,\dots,0)\in\F_{p}^{d}$
     \ForAll{$j$ with $m_{j}\le m_{i}+d-1$}
   \Comment{exponents contributing to the window $V_{i}$}
        \State $ \beta \gets$ $v_{(m_{i}-m_{j})} \in \F_p^d$  
           \Comment{ \autoref{lem:evalcost} to compute $v_{(m_{i}-m_{j})} \bmod p$}
        \State $\gamma \gets \gamma+h_{m_{j}}\cdot \beta \in \F_{p}^{d}$
     \EndFor
     \State $V_{i}^{(p)}\gets \gamma$
        \Comment{$V_{i}^p \equiv V_i \pmod p$}
  \EndFor
\EndFor
\ForAll{$i=1,\dots,t$}
  \ForAll{$r=0,\dots,d-1$}
     \State $c\gets$ CRT of $\bigl(V_{i,r}^{(p_{1})},\dots,V_{i,r}^{(p_{s})}\bigr)$, \Comment{$c\in[0,P)$}
     \State $V_{i,r}\gets c$ if $c<P/2$, and $c-P$ otherwise
        \Comment{$V_{i,r}=g_{m_{i}+r}$, \autoref{def:window}}
  \EndFor
\EndFor  

\end{algorithmic}
\end{algorithm}
\begin{proof}

 The quotient coefficient bound is already known due to \autoref{thm:height}. As in the selection of primes~\ref{sec:algo-primes}, we take the first $s+\tau$ many primes, which guarantees to contain at least $s \le B+1$ good primes $p_1,\dots,p_s$ with $\prod_{i=1}^{s} p_i > 2^{B+1}$, each of size at most $O(\log B)$ bits. Fix a good prime $p$. Since $p\nmid f_{0}$, the recurrence~\eqref{eq:initwindow} can be solved for $u_{k} \bmod p$, so the initial values and hence every state vector are well defined. For any fixed $i={1,\ldots t}$, the inner loop finds $j$ with $m_j \le m_i+d-1$, the vector $\beta$ stores the state vector over $\F_p$ $$v_{m_i-m_j} \equiv (u_{m_i-m_j}, u_{m_i-m_j+1}, \ldots, u_{m_i-m_j+d-1}) \pmod p$$ using \autoref{lem:evalcost}. The inner loop for $r =0,1, \ldots, {d-1}$, the $r$-th coordinate is
\[
\sum_{j\,:\,m_j\,\le \,m_i+r}h_{m_{j}}\,u_{m_{i}-m_{j}+r}
\;\equiv\;g_{m_{i}+r}\pmod p,
\]
by~\eqref{eq:convolution} together with the fact that the $r$-th entry of
$v_{m_{i}-m_{j}}$ is $u_{m_{i}-m_{j}+r}$ (index $r$ starts from $0$). The negative indices in the sequence $(u_{n})$ contribute $0$, hence dropped. Note that we already know $h_{m_j} \bmod p$ using \autoref{lem:reduction-cost} and the sum can have at most $t$ many terms since $h$ is a $t$-sparse polynomial to begin with. Now if we stack up all such $r$ to compute whole window $V_i$, then 

\[\sum_{j\,:\,m_{j}\;\le\: m_{i}+d-1} h_{m_{j}}\,v_{m_{i}-m_{j}}
\;\equiv\;\bigl(g_{m_{i}},\,g_{m_{i}+1},\,\dots,\,g_{m_{i}+d-1}\bigr)
\pmod p\]

The vector $\gamma$ accumulates over all such $j$ and finally outputs $V_i^{(p)}\equiv V_i \bmod p$. We compute windows with respect to each good prime $p_1, p_2, \ldots, p_s$ in this way. For any entry in this window, say $g_{m_i+r}$, we have all the necessary modular components $g_{m_i+r} \pmod {p_1}, \ldots, g_{m_i+r} \pmod {p_s}$ to reconstruct the integer value $g_{m_i+r}$. Let $P=\prod_{i=1}^{s}p_{i}$. The Chinese remainder theorem returns a value $c\in[0,P)$ congruent to the
entry $g_{m_i+r} \pmod P$. Since the true value $g_{m_i+r}$ is a \emph{signed} integer,
the algorithm takes the symmetric representative
\[
g_{m_i+r}=\begin{cases}c,& c<P/2,\\ c-P,& c\ge P/2,\end{cases}
\]
that is, the unique representative in $(-P/2,P/2)$. By
\autoref{thm:height} we have $|g_{m_i+r}|\le2^{B}$, and the primes were
chosen so that $P>2^{B+1}$, which implies that $|g_{m_i+r}|\le2^{B}<P/2$. The
representative is therefore $g_{m_i+r}$ itself. 

\textbf{{Time complexity.}}
We state the time complexity in three separate phases: prime selection, the modular
computation of the windows, and the final reconstruction.

\emph{Prime selection.} We enumerate the first $s+\tau$ primes, each with size   $O(\log (B+\tau))$ bits. Consequently a single operation over any such prime
costs $\Otilde(\log(B+\tau))$ bit operations. Primality testing of one
candidate costs $\poly(\log(B+\tau))$ bit operations, so testing all candidates till $O\bigl((s+\tau)\log(s+\tau)\bigr)$ costs $\Otilde(B+\tau)$ operations in total. Discarding the bad primes requires one division of $f_{0}$
by each candidate, at most $\Otilde(\tau+\log(B+\tau))$ bit operations per each prime, for a total of $\Otilde\bigl((B+\tau)\tau\bigr)$ bit operations. The total number of bit operations it takes for prime selection phase is therefore $\Otilde\bigl(B\tau+\tau^{2}\bigr)$.

\emph{Windows modular computation.} Fix a good prime $p$. By
\autoref{lem:reduction-cost}, we can compute $f\bmod p$ and $h\bmod p$
in $\Otilde\bigl((d+t)(\tau+\log p)\bigr)$ bit operations. The initial values
$u_{0},\dots,u_{2d-2}$ can be computed in $\Otilde(d)$ operations over $\F_{p}$ from \autoref{lem:init-values}, which is $\Otilde(d\log p)$ bit
operations. These are computed once per prime and reused in every call to the subroutine \autoref{lem:evalcost}. The total cost at step $5$ is $\Otilde\bigl((d+t)(\tau+\log p)+d\log p\bigr)$, where $\log p=\Otilde(\log (B+\tau))$. Each index satisfies $m_{i}-m_{j}<2^{\ell}$. Thus, each call to \autoref{lem:evalcost}  costs $\Otilde(d\ell)$ operations in $\F_{p}$. For a fixed $i$ the inner loop runs for $\{j:m_{j}\le m_{i}+d-1\}$, of size at most $t$. Each iteration thus makes one call to \autoref{lem:evalcost} and another $O(d)$ operations to update $\gamma$. For $t$ iterations, $V_{i}^{(p)}$ costs $\Otilde(dt\ell)$ operations in $\F_{p}$. For all $i=1,\dots,t$ this is $\Otilde(dt^{2}\ell)$ operations in $\F_{p}$, i.e.,\ $\Otilde\bigl(dt^{2}\ell\log(B+\tau)\bigr)$ bit operations. Including step 5, the cost per prime is $\Otilde\Bigl(\bigl(dt^{2}\ell+(d+t)\tau\bigr)\log(B+\tau)\Bigr)$ bit operations. Over the $s \le B+1$ good primes this gives $\widetilde O\big(B(dt^2\ell + (d+t)\tau)\big)$, which is at most $\widetilde O(B\tau t^2 d\ell)$.

\emph{Reconstruction.} There are $td$ window entries, and recovering each from its $s$ residues modulo a product of $B+1$ bits costs $\Otilde(B)$ bit operations by fast Chinese remaindering, for a total of $\Otilde(tdB)$.

\medskip
Adding the three phases, and noting that both \textit{prime selection} cost $\Otilde(B\tau+\tau^{2})$ and \textit{reconstruction} cost
$\Otilde(tdB)$ are dominated by the  \textit{windows modular computation} cost, the algorithm runs in overall
\[
\Otilde\bigl(B\,\tau \,t^{2}\,d\,\ell\bigr)
\]
many bit operations, where $B=O(\tau+\log t+d\ell)$ is polynomial in the input
size.
\end{proof}

\begin{theorem}[Single query without precomputation]\label{thm:query-direct}
Let $N\in\N$. Then, any quotient coefficient $g_{N}$ in the exact division
$g=h/f$ can be computed deterministically using at most
$\Otilde\bigl(B\tau td\ell\bigr)$ bit operations.
\end{theorem}
\begin{proof}
This is a special case of the windows computation, where we are only interested in computing a single arbitrary coefficient without using any explicit window for it. The approach is thus very similar to what we saw earlier in \autoref{alg:main}. $g_{N}=0$ unless $m_{1}\le N\le m_{t}-d$. For all other $N$, it satisfies
\[
g_{N}\;=\;\sum_{j\,:\,m_{j}\le N} h_{m_{j}}\,u_{N-m_{j}}.
\]
The summation has at most $t$ terms. Although we know the value of $g_N$ is
bounded by \autoref{thm:height}, $u_{N-m_j}$ can still be huge, and to
handle that we use the modular computations with good primes and then
reconstruct it using Chinese remaindering as already seen. For each prime $p$, $f\bmod p$ and $h \bmod p$ can be computed using $\Otilde\bigl((d+t)(\tau+\log p)\bigr)$ bit operations from \autoref{lem:reduction-cost}. We can directly compute $u_{N-m_j} \bmod p$ for each $j$ using \autoref{lem:evalcost} in $\Otilde(d\log(N-m_j))=\Otilde(d\ell)$ many $\F_p$ operations and computing all $t$ such coefficients, it takes a total of $\Otilde(td\ell)$ many operations over $\F_p$. The total cost per prime is $\Otilde(td\ell \log p+(d+t)\tau)$ many bit operations and we do this for $s \leq B+1$ many good primes, which costs $\Otilde(B td\ell \log B+B(d+t)\tau)$ bit operations as $\log p=O(\log B)$ for all good primes $p$. Then the Chinese remainder reconstruction takes another $\Otilde(B)$ many bit operations, and including the cost of selecting good primes $\Otilde(B\tau+\tau^2)$, the overall cost is $\Otilde(B td\ell+\tau(\tau+B))$,  which is at most $\Otilde(B\,\tau\, t\,d\,\ell)$ bit operations.
\end{proof}

\begin{theorem}[Batch queries using the windows]\label{prop:batch-query}
Let $V_{1},\dots,V_{t}$ be the windows precomputed by \autoref{alg:main}. Then any set of quotient coefficients $\{g_{N_1}, g_{N_2}, \ldots, g_{N_M}\}$ can be computed in total $\Otilde\,\bigl(B\,d\,\ell\,(\tau t^2 + M)\bigr)$ bit operations. In particular, for $M=\Omega(\tau t^2)$ the cost per coefficient is smaller by a factor $\tau t$ than without preprocessing.
\end{theorem}
\begin{proof}
Let us consider a particular index $N_i$, and here we write $N$ for $N_i$. We invoke \autoref{alg:main}, which outputs the modular windows $V_1^{(p)},\dots,V_t^{(p)}$ for every good prime. Let $j$ be the unique index with $m_{j}\le N<m_{j+1}$, and recall $V_{j}^{(p)} \equiv (g_{m_{j}},\dots,g_{m_{j}+d-1}) \pmod p$. For $n\ge0$ let $w_n=(g_n,\dots,g_{n+d-1})^{\top}$ be the state vector of $g$, so $V_j^{(p)}\equiv w_{m_j} \pmod p$. If $N\le m_{j}+d-1$, then $g_{N}$ is the $(N-m_{j}+1)$-th entry of $V^{(p)}_{j}$ and is read off directly. Otherwise $N\ge m_{j}+d$. Every index in the open gap $(m_{j},m_{j+1})$ lies outside the support of $h$, so on this gap the coefficients of $g$ follow the $\mathrm{rev}(f)$ recurrence. Since $N<m_{j+1}$, the indices $m_{j}+1,\dots,N$ used below all lie inside the gap, and applying the recurrence at these indices gives
\begin{equation}\label{eq:query}
g_{N}\;\equiv \;\langle e_{1}, C^{\,N-m_{j}}\,w_{m_j} \rangle  \pmod p,
\end{equation}
 where $e_1$ is the first standard basis vector. Note $C^{N-m_j} w_{m_j}$ gives $w_N = (g_N, \dots, g_{N+d-1})$ only when $N+d-1 < m_{j+1}$. We use \autoref{lem:evalcost} to compute $g_N$ from the initial values provided by the 
 window $V_{j}^{(p)}=w_{m_j}$ in time $\Otilde \bigl(d\log (N-m_j)\bigr)=\Otilde(d\ell)$ over $\F_p$. Over each such $s\le B+1$ good prime this takes $\Otilde(d\ell)$ field operations, hence $\Otilde(B\,d\,\ell)$ bit operations in total for the modular construction. Then the Chinese remainder costs an additional $\Otilde(B)$ bit operations for a single recovery. So one arbitrary coefficient costs $\Otilde(B\,d\,\ell)$ bit operations, and all $M$ of them together cost $\Otilde(M\,B\,d\,\ell)$. The preprocessing of the modular windows in \autoref{alg:main} costs $\Otilde(B\,\tau\,t^2\,d\,\ell)$ bit operations. Hence the overall cost is
\[
\Otilde\,\bigl(B\,\tau\,t^2\,d\,\ell \;+\; M\,B\,d\,\ell\bigr)
\;=\;\Otilde\,\bigl(B\,d\,\ell\,(\tau t^2 + M)\bigr).
\]
For $M=\Omega(\tau t^2)$, this is $\Otilde(M\,B\,d\,\ell)$ time, compared to $\Otilde(M\,B\,\tau\,t\,d\,\ell)$ when each query is answered separately without precomputation using \autoref{thm:query-direct}, a saving of factor $\tau t$.
\end{proof}

If the $M$ queries need only a few distinct windows, it suffices to build those particular windows. A window containing a single query is not worth building, and it is better to compute that coefficient directly by \autoref{thm:query-direct}. Building all $td$ window entries costs $\widetilde O(B\tau t^{2}d\ell)$, so the average cost per entry is $\widetilde O(B\tau t\ell)$, which is a factor $d$ less compared to a single direct query.

\autoref{thm:height}, \autoref{thm:query-direct} and \autoref{thm:algo}, together with \autoref{prop:batch-query}, prove our informal \autoref{thm:informal2}.

\begin{remark}[Extension to $\Q$]\label{rem:rationals}
Although our exact division results are stated over $\Z$, the results easily extend to rationals using bookkeeping. Let $f,h\in\Q[x]$ with $f(0)\neq0$ and the promise $f\mid h$. Write $f=c^{-1}F$ and $h=\zeta^{-1}H$ with $F,H\in\Z[x]$, $F$ primitive, and $c,\zeta\in\Q$. By Gauss's lemma the promise
$f\mid h$ gives $H/F\in\Z[x]$, and
\[
\frac{h}{f}=\frac{c}{\zeta}\cdot\frac{H}{F}.
\]
Thus $h/f$ is the integer quotient $H/F$ scaled by the single rational constant $\frac{c}{\zeta}$. Hence, \autoref{thm:height} and~\autoref{thm:algo} apply directly to $H/F$, and each coefficient of $h/f$ is recovered by scaling it with $\frac{c}{\zeta}$. 
\end{remark}

The exact division result also works over all finite fields $\F$ assuming $f(0) \neq 0$. This is a corollary of our overall approach for the integer setting. 

\paragraph{AI Disclosure.} The height bound in \autoref{thm:height} uses some ideas partly suggested by \emph{Claude Fable 5} while investigating the tightness of existing height bounds. We take inspiration from the related work of Giorgi, Grenet, and Perret~du~Cray~\cite{ggp21}, and use a modified version of their approach to prove \autoref{thm:height}. However, the idea of exploiting the factors of the divisor polynomial when it has low degree was initially suggested by Claude. Without this bound, we could have used the existing height bound of Nahshon and Shpilka~\cite{ns24new} to derive our main result, albeit with somewhat slightly worse parameters. The author has verified the correctness and takes full responsibility in case of any error. Generative AI has been used for literature survey and copy-editing.

\paragraph{Acknowledgments.}  The author is grateful to Gorav Jindal, Mrinal Kumar and Amit Sinhababu for many insightful discussions. The author is thankful to Mrinal Kumar for his constant encouragement throughout this work. We thank the anonymous reviewers for their helpful comments, which helped us improve the previous version of the manuscript in several ways.

\bibliography{paper}

\end{document}